\documentclass[aps,prl,twocolumn,10pt,superscriptaddress,nofootinbib,floatfix]{revtex4-2}
\usepackage[T1]{fontenc}
\usepackage{lmodern}
\ifdefined\pdfgentounicode
  \input{glyphtounicode}
\fi
\usepackage{amsmath,amssymb,mathtools}
\usepackage{bm}
\usepackage{verbatim}
\usepackage[dvipsnames]{xcolor}
\usepackage{tikz}
\usetikzlibrary{arrows.meta,positioning,calc}
\usepackage[colorlinks=true,linkcolor=blue!60!black,citecolor=blue!60!black,urlcolor=blue!60!black]{hyperref}

\hypersetup{pdftitle={Angular Phase-Space Integrals Are Multiple Polylogarithms},
 pdfauthor={Taushif Ahmed, Syed Mehedi Hasan, Andreas Rapakoulias}}
\newcommand{\eps}{\epsilon}
\newcommand{\dd}{\mathrm d}
\newcommand{\one}{\boldsymbol 1}
\newcommand{\Disc}{\operatorname{Disc}}
\newcommand{\divg}{\operatorname{div}_{\Delta}}
\newcommand{\cJ}{\mathcal J}
\newcommand{\Li}{\operatorname{Li}}
\newcommand{\heading}[1]{\textit{#1}---}

\newif\ifappendSM \appendSMtrue

\newcommand{\EM}[1]{\hyperlink{em:#1}{[EM-#1]}}
\newcommand{\emhead}[2]{\par\noindent\setcounter{equation}{0}%
  \renewcommand{\theequation}{#1\arabic{equation}}%
  \renewcommand{\theHequation}{EM#1.\arabic{equation}}%
  \hypertarget{em:#1}{}\textit{#1. #2}---\ignorespaces}
\begin{document}

\title{Angular Phase-Space Integrals Are Multiple Polylogarithms}

\author{Taushif Ahmed}
\email{taushif.ahmed@ur.de}
\affiliation{Institute for Theoretical Physics, University of Regensburg, 93040 Regensburg, Germany}
\author{Syed Mehedi Hasan}
\email{syed-mehedi.hasan@ur.de}
\affiliation{Institute for Theoretical Physics, University of Regensburg, 93040 Regensburg, Germany}
\author{Andreas Rapakoulias}
\email{arapakoulias@smu.edu}
\affiliation{Department of Physics, Southern Methodist University, Dallas, TX 75275, USA}
\affiliation{Institute for Theoretical Physics, University of Regensburg, 93040 Regensburg, Germany}

\begin{abstract}
Phase-space integrals of real radiation need not, in general, evaluate to multiple polylogarithms. We prove that unrestricted angular integrals of propagators with timelike or null reference momenta are nevertheless combinations of multiple polylogarithms with algebraic arguments at every order in the dimensional regulator, for any multiplicity, masses and integer powers. Elliptic and more general functions in tree-level real emission can therefore arise only from the remaining phase-space integrations. We also prove two conjectures, the recurrence that lowers the number of propagators at the cost of a shift in dimension and the closed form of the collinear pole. Beyond the proof, we compute four-propagator integrals analytically through fifth order in the regulator and obtain the first five-propagator results.
\end{abstract}

\maketitle

\raggedbottom
\section{Introduction}
Precision collider predictions require integrations over the phase space of radiated particles. A central question is which special functions these integrations generate. Multiple polylogarithms (MPLs), which generalize logarithms and dilogarithms, are well understood, whereas elliptic and more general functions require additional methods. Even the phase-space volume of three massive particles can involve elliptic functions, generated by an integration over a pair invariant mass~\cite{Remiddi:2016gno}. Can the integration over a single unrestricted solid angle produce such functions? In the rest frame of a decaying pair, direction-dependent tree-level propagator denominators are affine linear in the unit decay direction $\hat{\boldsymbol q}$. At fixed pair invariant mass and fixed momenta outside the pair, denominators of fixed sign define a universal angular family. These integrals occur in next-to-leading- and next-to-next-to-leading-order cross sections~\cite{Ellis:1979sj,Schellekens:1981kq,Duke:1982bj,vanNeerven:1985xr,Beenakker:1988bq,Matsuura:1988sm,Hamberg:1990np}, subtraction schemes~\cite{Somogyi:2013yk,Devoto:2023rpv}, soft functions~\cite{Anastasiou:2013srw,Caola:2018pxp,Baranowski:2024ysi,Agarwal:2026dnj}, and semi-inclusive deep-inelastic scattering (SIDIS)~\cite{Ahmed:2024owh,Goyal:2023zdi,Goyal:2024tmo,Goyal:2024emo,Bonino:2024qbh,Bonino:2024wgg,Haug:2025ava,Goyal:2025bzf}.

The complexity grows rapidly with the number of denominators, their masses and powers, and the required order in $\eps=(4-d)/2$. All-order expressions are known for one and two denominators~\cite{Somogyi:2011ir,Lyubovitskij:2021ges,Wunder:2024btq}. At three denominators the massless master is known to all orders, with a branch-integral representation for massive cases~\cite{Haug:2025sre}; explicit expansions were previously obtained through $\eps^2$ without masses and $\eps$ with masses~\cite{Haug:2024yfi,Ahmed:2024pxr}. At four denominators, results were previously obtained through the finite term, with one mass~\cite{Salvatori:2024nva} and for all mass patterns~\cite{Haug:2025sre,Ahmed:2025yrx,Ahmed:2026sho}; see also Ref.~\cite{Smirnov:2024pbj}. All these coefficients are Goncharov polylogarithms (GPLs), a representation of MPLs~\cite{Goncharov:2001iea}. Yet even a double integral of logarithmic differentials can give a period outside the GPL class~\cite{Duhr:2020gdd}. With four or more directions, simultaneous rationalization of the Gram square roots is not generally possible. Two results were established through four denominators and conjectured beyond. The first is a recurrence for unit powers that relates each integral to those with one denominator fewer and to itself in $d+2$ dimensions~\cite{Haug:2025sre}; the second is a closed formula for the collinear pole~\cite{Smirnov:2024pbj}.

\begin{figure}[tb]
\centering
\begin{tikzpicture}[
  font=\footnotesize,
  node/.style={circle,fill=black,inner sep=1.1pt},
  face/.style={-{Stealth[length=3.2pt]},gray!70!black,thin},
  dshift/.style={-{Stealth[length=3.2pt]},black,thin},
  descend/.style={-{Stealth[length=4.5pt]},very thick,blue!70!black},
  >=Stealth]
\begin{scope}
  \def\dx{0.82}\def\dy{0.62}
  \fill[blue!8] (-0.25,3*\dy-0.22) rectangle (2*\dx+0.25,3*\dy+0.22);
  \node[anchor=south,blue!60!black,align=center,font=\scriptsize] at (\dx,3*\dy+0.2) {function class and\\[-1pt] massless limit};
  \foreach \i in {0,1,2}{
    \foreach \j in {0,1,2,3}{
      \node[node] (n\i\j) at (\i*\dx,\j*\dy) {};
    }
  }
  \foreach \i/\im in {1/0,2/1}{
    \foreach \j in {0,1,2,3}{ \draw[face] (n\i\j) -- (n\im\j); }
    \foreach \j/\jp in {0/1,1/2,2/3}{ \draw[dshift] (n\i\j) -- (n\i\jp); }
  }
  \foreach \j/\jp in {0/1,1/2,2/3}{ \draw[dshift] (n0\j) -- (n0\jp); }
  \node[gray!70!black,below,font=\scriptsize] at ($(n10)!0.5!(n20)$) {$x_{n,i}$};
  \node[left,font=\scriptsize] at ($(n20)!0.5!(n21)$) {$y_n$};
  \foreach \i/\lab in {0/{n{-}2},1/{n{-}1},2/{n}}{ \node[below=7pt,font=\scriptsize] at (n\i0) {$\lab$}; }
  \node[left=3pt,font=\scriptsize] at (n00) {$4{-}2\epsilon$};
  \node[left=3pt,font=\scriptsize] at (n01) {$6{-}2\epsilon$};
  \node[left=3pt,font=\scriptsize] at (n03) {$d_0{-}2\epsilon$};
  \node[left=3pt,font=\scriptsize] at ($(n01)!0.5!(n03)$) {$\vdots$};
  \draw[descend] (2*\dx+0.42,3*\dy) -- node[right,align=left,font=\scriptsize]{Eq.~\eqref{eq:HSW}} (2*\dx+0.42,0);
  \node[font=\small] at (-0.95,3*\dy+0.45) {(a)};
\end{scope}
\begin{scope}[xshift=5.25cm,yshift=0.95cm]
  \def\r{0.78}
  \draw[thick] (0,0) circle (\r);
  \coordinate (A) at (180:\r);
  \draw[thick] (A) -- ++(-0.55,0) node[left,font=\scriptsize] {$R$};
  \node[node] at (A) {};
  \node[font=\scriptsize] at (132:\r+0.25) {$D_0$};
  \node[font=\scriptsize] at (232:\r+0.25) {$D_1$};
  \draw[red!75!black,dashed,thick] (95:1.25) .. controls (150:0.35) and (210:0.35) .. (265:1.25);
  \foreach \a in {75,25,-25,-75}{
    \node[node] at (\a:\r) {};
    \draw (\a:\r) -- (\a:\r+0.38);
  }
  \node[font=\scriptsize] at (50:\r+0.3) {$D_2$};
  \node[font=\scriptsize] at (0:\r+0.22) {$\vdots$};
  \node[font=\scriptsize] at (-50:\r+0.42) {$D_{n+1}$};
  \node[align=center,font=\scriptsize] at (0,-1.55) {$\mathrm{Disc}_s\,\mathcal L_{n+2}\ \propto\ I_n$};
  \node[font=\small] at (-1.55,1.43) {(b)};
\end{scope}
\end{tikzpicture}
\caption{(a) The dimensional recurrence~\eqref{eq:HSW} on the lattice of multiplicity $n$ and dimension $d$. Each integral is a sum of its faces at the same $d$ (gray, weights $x_{n,i}$) and of itself at $d+2$ (black, weight $\propto y_n$). The function class is established at $d_0-2\eps$ (band), where also the massless limit is taken, and Eq.~\eqref{eq:HSW} descends to $4-2\eps$. (b) For massive directions $I_n$ is proportional to the discontinuity in $s=R^2$ of a one-loop integral with $n+2$ propagators across the cut of $D_0$ and $D_1$ (dashed), Eq.~\eqref{eq:exactcut}.}
\label{fig:scheme}
\end{figure}
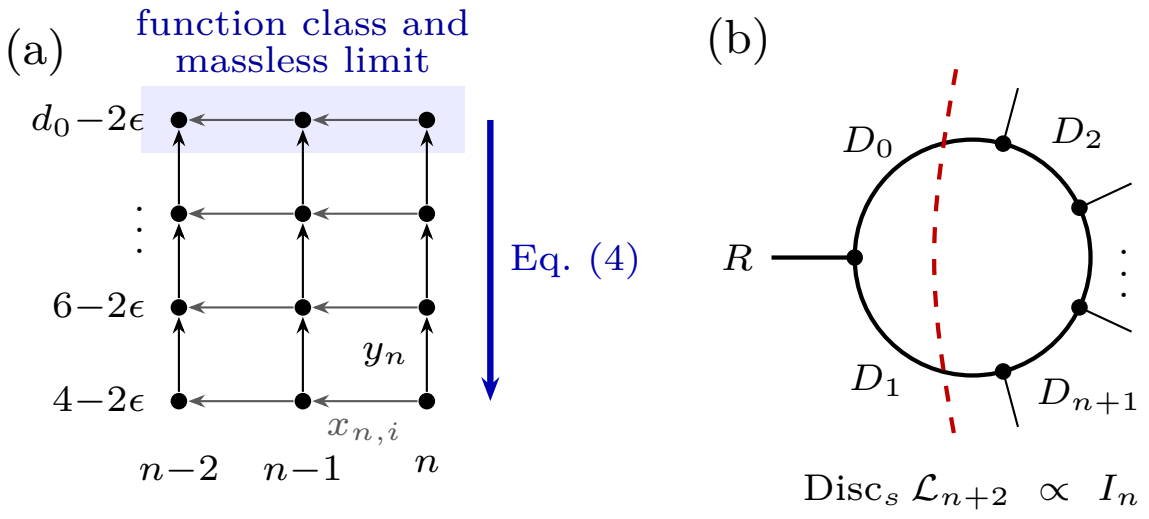

In this Letter we establish that no functions beyond MPLs are needed for this angular family. Our main results are fourfold. (i)~We prove the conjectured dimensional recurrence~\cite{Haug:2025sre} at arbitrary multiplicity using Stokes' theorem on the Feynman-parameter simplex [Fig.~\ref{fig:scheme}(a)]. (ii)~We prove that every Laurent coefficient is a GPL expression with algebraic arguments, for arbitrary multiplicity, masses and integer powers, including null directions with collinear poles. (iii)~We establish the conjectured collinear residue~\cite{Smirnov:2024pbj} at arbitrary multiplicity. (iv)~We obtain four-denominator coefficients through $\eps^5$ without masses and $\eps^4$ with one mass, and the first generic five-denominator results. An exact two-particle cut [Fig.~\ref{fig:scheme}(b)] connects the massive angular integrals to the recent one-loop MPL theorem of Mork~\cite{Mork:2026wie}, building on Ref.~\cite{Duhr:2025azh}. Our direct proof rederives the regulator recursion through a finite-auxiliary-mass identity without intermediate orthoscheme decompositions, and treats the singular massless limit separately.

\section{Angular integrals and dimensional recurrence}
\flushbottom
We use $d=4-2\eps$ and metric $(+,-,\ldots,-)$. Let $q=(1,\hat{\boldsymbol q})$ be the null integration direction and $p_a=(1,\boldsymbol\beta_a)$ the energy-normalized reference vectors. Define
\begin{align}
 P_{ab}&=p_a\cdot p_b=1-\boldsymbol\beta_a\cdot\boldsymbol\beta_b,
 \label{eq:Pab}\\
 I_{j_1\ldots j_n}(P;\eps)&=\frac1{\Omega_{d-3}}
 \int\dd\Omega_{d-1}(q)\prod_{a=1}^n(p_a\cdot q)^{-j_a},
 \label{eq:def}
\end{align}
where the integral covers the full solid angle and $\Omega_D=2\pi^{D/2}/\Gamma(D/2)$. Timelike and null reference vectors, with positive and vanishing $P_{aa}$, are called massive and massless; a negative power denotes a numerator. The variables of Refs.~\cite{Ahmed:2024pxr,Ahmed:2025yrx} are $v_{ab}=P_{ab}/2$ and $v_{aa}=P_{aa}/4$.

\textit{Theorem: For timelike or null reference vectors and integer powers, every Laurent coefficient of Eq.~\eqref{eq:def} at $\eps=0$ is a finite sum of products of GPLs whose letters, endpoints, and prefactors are algebraic in the invariants $P_{ab}$.}

We include zeta values and $i\pi$ in the GPL algebra. The statement holds on the physical branch; coincident null directions are merged first, and exceptional configurations are reached as regularized limits. Near four dimensions the massless coefficients are not the termwise limits of the massive ones.

A dimensional recurrence lets us work where the angular integral converges. We write $I_n$ for unit powers, $I_{n-1}^{(\bar i)}$ for the integral without $p_i$, and $I_0=2\pi/(d-3)$. Define the determinants
\begin{equation}\label{eq:XY}
 X_n=(-1)^{n-1}\det P,\ \ Y_n=\det(\one\one^T\!-\!P),
\end{equation}
where $\one$ is the column of ones; the second is the Gram determinant of the spatial vectors. For nonvanishing $X_n$ we define the weights $x_n=P^{-1}\one$ and the ratio $y_n=Y_n/X_n$. Then, for every multiplicity and as a meromorphic identity in the dimension,
\begin{equation}\label{eq:HSW}
 I_n(d)=\sum_{i=1}^n x_{n,i}\,I_{n-1}^{(\bar i)}(d)
 +\frac{n+1-d}{d-3}\,y_n\,I_n(d+2).
\end{equation}
Only the last term retains all denominators, and it vanishes with $Y_n$. Equation~\eqref{eq:HSW} was obtained for three denominators from a shift that changes propagator powers~\cite{Haug:2024yfi}, derived for four, and conjectured for any number in Eq.~(4.2) of Ref.~\cite{Haug:2025sre}. It is the angular counterpart of the one-loop dimensional recurrence~\cite{Bern:1992em,Bern:1993kr,Tarasov:1996br,Fleischer:1999hq}: for massive vectors, taking its discontinuity with the cut identity~\eqref{eq:exactcut} reproduces Eq.~\eqref{eq:HSW} with the same coefficients~\EM{D}. Our direct proof also covers massless directions, for which the cut requires a limiting prescription.

For two or more denominators we use Feynman parameters on the simplex $\Delta=\{x_a\geq0,\ \one^Tx=1\}$, with measure $\dd x=\prod_a\dd x_a\,\delta(1-\one^Tx)$. The combined denominator contains the vector $p(x)=\sum_ax_ap_a$, whose square is $x^TPx$, and its angular integral is a hypergeometric function of the squared velocity,
\begin{equation}\label{eq:FP}
 I_n(d)=\frac{2\pi\Gamma(n)}{d-3}\!\int_\Delta\!\dd x\,
 {}_2F_1\bigl(\tfrac n2,\tfrac{n+1}2;\tfrac{d-1}2;1-x^TPx\bigr).
\end{equation}
The Euler integral of the hypergeometric function, with parameter $t$, replaces $P$ by $M(t)=(1-t)\one\one^T+tP$, the matrix of the slowed-down vectors $(1,\sqrt t\,\boldsymbol\beta_a)$. It leaves a simplex integral with exponent $(n+1)/2$,
\begin{equation}\label{eq:simplex}
 \cJ_m(a;M)=\int_\Delta\dd x\,(x^TMx)^{-a}.
\end{equation}
For exactly this exponent, integration by parts on the simplex leaves no bulk term, and Stokes' theorem gives
\begin{equation}\label{eq:face}
 \cJ_m\bigl(\tfrac{m+1}2;M\bigr)
 =\frac1{m-1}\sum_{i=1}^m(M^{-1}\one)_i\,
 \cJ_{m-1}\bigl(\tfrac{m-1}2;M_{\bar i}\bigr),
\end{equation}
where $M_{\bar i}$ lacks row and column $i$~\EM{A}. Each face omits one denominator. Since $M(t)^{-1}\one=x_n/L(t)$ with $L(t)=1+y_n(1-t)$, we find
\begin{equation}\label{eq:onefold}
 I_n(d)=K_n(d)\int_0^1\dd t\,w_d(t)\,
 \frac{\sum_i x_{n,i}\Phi_i(t)}{L(t)},
\end{equation}
with $\Phi_i(t)$ the face integrals of Eq.~\eqref{eq:face} for $M(t)$, the measure $w_d(t)=t^{n/2-1}(1-t)^{(d-3-n)/2}$ and
\begin{equation}\label{eq:Kn}
 K_n(d)=\frac{2\pi\Gamma(n-1)}{d-3}\,
 \frac{\Gamma((d-1)/2)}{\Gamma(n/2)\Gamma((d-1-n)/2)}.
\end{equation}
Replacing the ratio by $\Phi_i$ gives the face integral $I_{n-1}^{(\bar i)}(d)$. Subtracting the weighted sum of faces from Eq.~\eqref{eq:onefold} therefore replaces $1/L$ by $1/L-1=-y_n(1-t)/L$. The extra factor $1-t$ shifts the measure to $d+2$, and $K_n(d)/K_n(d+2)=(d-n-1)/(d-3)$. This proves Eq.~\eqref{eq:HSW}. For a single denominator the relation follows from Gauss-function contiguity~\EM{A}. All dependence on the dimension in Eq.~\eqref{eq:onefold} is in the measure. For nondegenerate timelike data the face kernels are hyperbolic simplex volumes divided by $\sqrt{|\det M_{\bar i}(t)|}$~\cite{Davydychev:1997wa,Bourjaily:2019exo}.

\section{Why the expansion stays polylogarithmic}
We first describe the idea. A Feynman-parameter integral of a quadratic form over a simplex with $N$ vertices, Eq.~\eqref{eq:simplex}, has the parametric structure of a one-loop $N$-point integral, with faces corresponding to pinched propagators. At exponent $N/2$ it is related to a hyperbolic simplex volume, known in terms of GPLs~\cite{Rudenko}. Dimensional regularization shifts the exponent. We generate the shift by integrating over a common auxiliary mass, which amounts to adding one vertex to the simplex. Repetition trades higher Laurent orders for more vertices until only known volumes and explicit polylogarithms remain. The algebraic limits that remove the auxiliary vertices preserve the GPL class~\EM{B}. This avoids integrating GPL expressions containing several independent square roots.

Consider the simplex integral~\eqref{eq:simplex} with at least two vertices, for a symmetric matrix $Q$ whose quadratic form has positive real part on the closed simplex. Set $a_N=\lfloor N/2\rfloor$ and $F_N(Q)=\Gamma(a_N)\cJ_N(a_N;Q)$. In the application the exponent is $a+\delta$ with an integer $a\geq a_N$ and $\delta=-\eps$.

(i) \textit{Volumes.} For even $N$ and $Q$ the Gram matrix of timelike vectors, $F_N(Q)$ is $\Gamma(N/2)$ times the volume of their hyperbolic simplex divided by $\sqrt{|\det Q|}$~\cite{Davydychev:1997wa}. The simplex is cut into orthoschemes, simplices with a chain of right angles, whose Gram data are algebraic in $Q$~\cite{Ren:2023tuj,Duhr:2025azh}. Rudenko's formula gives the volume of an orthoscheme of odd dimension $N-1$ through polylogarithms with algebraic arguments~\cite{Rudenko,Ren:2023tuj}; this is why the construction is organized around an even number of vertices. Both sides are analytic on the positive-real-part domain after consistent continuation from timelike Gram matrices~\cite{Zhao}; added vertices need not admit a real hyperbolic realization. For odd $N\geq3$, a projective integration adds a vertex at infinity~\EM{B}.

(ii) \textit{The regulator as a mass.} Let $Q_\sigma=Q+\sigma\one\one^T$ add a common squared mass $\sigma$, which shifts the quadratic form by $\sigma$ on the simplex. A beta integral then gives, for $-a_N<\operatorname{Re}\delta<0$,
\begin{equation}\label{eq:aux}
 \int_0^\infty\!\!\dd\sigma\,\sigma^{-1-\delta}F_N(Q_\sigma)
 =\Gamma(-\delta)\Gamma(a_N+\delta)\cJ_N(a_N+\delta;Q).
\end{equation}
This is the auxiliary-mass representation of Duhr and Mork~\cite{Duhr:2025azh}. Let $A_{N,k}(Q)$ denote the coefficient of $\delta^k$ on the left-hand side. Beyond the leading one, these coefficients are logarithmic moments of $F_N(Q_\sigma)$~\EM{B}.

(iii) \textit{Adding a vertex.} Let $E_\mu(Q)$ be the matrix $Q$ with one more row and column, all of whose new entries equal a positive number $\mu$: one more propagator, of squared mass $\mu$, coupled equally to all others. For even $N$,
\begin{equation}\label{eq:vertex}
 F_{N+1}\bigl(E_\mu(Q)+\sigma\one\one^T\bigr)
 =\frac12\int_\sigma^\infty\!\dd v\,\frac{F_N(Q_v)}{\mu+v}.
\end{equation}
An integral over the common mass is thus itself a simplex integral with one more vertex. The identity follows from one change of variables for the new Feynman parameter~\EM{B}.

(iv) \textit{Recursion.} Integration by parts in the common mass with Eq.~\eqref{eq:vertex} trades one power of its logarithm for the extra vertex. For even $N$ and $k\geq0$,
\begin{multline}\label{eq:rec}
 A_{N,k}(Q)=\lim_{\mu\to0^+}\Bigl[-2A_{N+1,k-1}\bigl(E_\mu(Q)\bigr)\\
 +F_N(Q)\,\Li_{k+1}\bigl(-\tfrac1\mu\bigr)\Bigr],
\end{multline}
with $A_{N,-1}=-F_N$. The polylogarithm cancels the logarithmic growth of the first term, and the limit exists by dominated convergence. For odd $N$ a second limit, $A_{N,k}(Q)=\lim_{\Lambda\to\infty}2\Lambda\,A_{N+1,k}(E_\Lambda(Q))$, returns to an even number of vertices. For orthoschemes, Mork derived the recursion from Schl\"afli's differential formula. Equations~(3.18) and (3.30) of Ref.~\cite{Mork:2026wie} give Eq.~\eqref{eq:rec} for $k=0$ and general $k$, respectively. In contrast, our change of variables proves the primitive identity~\eqref{eq:vertex} exactly at finite mass of the new vertex, directly for general matrices. Orthoschemes enter only in the terminal volumes of step~(i).

For even $N$, $k+1$ applications of Eq.~\eqref{eq:rec}, with the odd-vertex conversion, leave only volumes and explicit polylogarithms with at most $N+2k+2$ vertices. Near the limiting values of the vertex masses a GPL with algebraic arguments has an expansion in powers and logarithms of the small parameter whose coefficients are again GPLs with algebraic arguments~\cite{Brown:2009qja,Panzer:2014caa}, and the limit is its constant term~\EM{B}. Equation~\eqref{eq:EMflux} raises the exponent by integers, so the result holds for every integer $a\geq a_N$. This also recovers the scalar one-loop MPL property at the corresponding exponents~\cite{Duhr:2025azh,Mork:2026wie}.

A radial substitution in Eq.~\eqref{eq:FP} gives the symmetric Euler representation~\cite{Haug:2025sre,Smirnov:2024pbj},
\begin{equation}\label{eq:Euler}
 I_n(d)=\frac{2^{1-n}\pi\,\Gamma(d-3)}{\Gamma(d-n-2)}
 \int_{\mathbb R_+^n}\!\dd^nu\;F(u)^{-(d-2)/2},
\end{equation}
with $F(u)=1+\sum_au_a+\tfrac14u^TPu$. This polynomial is the quadratic form of
\begin{equation}\label{eq:Qframe}
 \mathcal Q=\begin{pmatrix}1&\frac12\one^T\\[2pt] \frac12\one&\frac14P\end{pmatrix}
\end{equation}
at $x=(1,u)$, and $\mathcal Q$ is the Gram matrix of the frame vector $(1,\boldsymbol 0)$ and the vectors $p_a/2$. A projective rescaling identifies Eq.~\eqref{eq:Euler} with an algebraic limit of a simplex integral with one more vertex~\EM{C}. For massive vectors this limit commutes with the Laurent expansion at $d=d_0-2\eps$, with even $d_0\geq2\lfloor n/2\rfloor+4$. The GPL property there follows from the simplex recursion. Equation~\eqref{eq:HSW} then lowers the dimension [Fig.~\ref{fig:scheme}(a)]: it gives $I_n(d)$ in terms of $I_n(d+2)$ and lower-multiplicity integrals at the same $d$. Its dimension-dependent denominator $d-3$ does not vanish at any of the even dimensions on the descent, and no division by the Gram ratio is needed. Induction on multiplicity and $(d_0-4)/2$ dimension steps establishes the result at $4-2\eps$.

Massless directions need more care, because near four dimensions the massless limit does not commute with the Laurent expansion. One denominator shows why. For a massive vector the finite term in four dimensions is $(\pi/\beta)\log[(1+\beta)/(1-\beta)]$, with $\beta$ the velocity. It diverges in the massless limit, whereas the exactly massless integral is $I_1=-\pi/\eps$: the mass logarithm has turned into a collinear pole. We therefore first take the massless limit in the high dimension. Near an isolated null direction the angular measure behaves as $\theta^{d-3}\dd\theta$ and a unit-power denominator as $\theta^2$, making the collinear region uniformly integrable on a small disc in $\eps$ for $d_0>4$. The limit commutes with the expansion there~\EM{C}. The descent in dimension is unchanged; for unit powers its poles are inherited from the one-denominator base case. Higher positive powers follow by reference-energy differentiation before the massless limit and differentiation of the recurrence, while tensor moments treat numerators~\EM{C}.

For unit powers and distinct null directions, the same recurrence proves the conjectured collinear residue~\cite{Smirnov:2024pbj}:
\begin{equation}\label{eq:pole}
 \underset{\eps=0}{\operatorname{Res}}\,I_n(4-2\eps)
 =-\pi\sum_{i:\,P_{ii}=0}\ \prod_{j\ne i}P_{ij}^{-1}.
\end{equation}
The shifted integral, two dimensions higher, is finite, so the residues come only from the faces. For a null vector $k$ the faces supply the common product $\prod_{j\ne k}P_{kj}^{-1}$, multiplied by a sum of coefficients that equals one because $\sum_{i\neq k}x_{n,i}P_{ki}=(Px_n)_k=1$. Equivalently, each isolated collinear cone contributes $-\pi/\eps$ times the other denominators evaluated in that direction.

For massive unit-power integrals at the high dimension $d_0-2\eps$, the coefficient of $\eps^k$ ($k\geq0$) requires at most $n+2k+1$ simplex vertices~\EM{B}. Each additional order raises the bound on the transcendental weight by at most one. For two massless vectors the weight increases by exactly one at each order~\cite{Lyubovitskij:2021ges,Haug:2025sre},
\begin{equation}\label{eq:pair}
 I_{11}=\frac{2\pi}{P_{12}}\Bigl[-\frac1\eps+\sum_{k\geq0}\eps^k\,\Li_{k+1}\Bigl(1-\frac2{P_{12}}\Bigr)\Bigr].
\end{equation}

\section{Relation to one-loop integrals}
Phase-space integrals are cuts of loop integrals~\cite{Anastasiou:2002yz}. A two-particle cut [Fig.~\ref{fig:scheme}(b)] fixes the energy and the magnitude of the spatial loop momentum, leaving only the angular integration. For massive reference vectors and unit powers we choose a one-loop integral $\mathcal L_{n+2}^{(d)}$ with $n+2$ propagators so that cutting $D_0$ and $D_1$ leaves one angular denominator per remaining propagator~\EM{D}. We obtain
\begin{equation}\label{eq:exactcut}
 I_n(d)=\frac{2^n\sqrt2}{i\sqrt\pi}\,
 e^{-\gamma_E\eps}\,\Gamma\!\left(\frac{d-3}2\right)
 \Disc_s\mathcal L_{n+2}^{(d)},
\end{equation}
where $\Disc_sF=F(s+i0)-F(s-i0)$ is taken in the invariant mass $s$ of the cut channel, with the other invariants fixed. All other channels are below threshold, so the discontinuity fixes the branch~\cite{Cutkosky:1960sp}; see Refs.~\cite{Abreu:2017ptx,Abreu:2017mtm} for cuts defined through residues. \EM{D} gives the momenta, the Jacobian and the normalization. For a null reference vector the corresponding channel sits at its threshold. The massive cut argument therefore requires a regulated limiting prescription, not termwise specialization at $d=4-2\eps$.

\section{Where many denominators are needed}
With four-dimensional external momenta, a scalar one-loop integral reduces through its finite term to boxes and lower-point integrals~\cite{Melrose:1965kb,vanNeerven:1983vr,Bern:1993kr}; cutting two lines of a box leaves two angular denominators~\cite{vanNeerven:1985xr}. Strictly four-dimensional reference momenta have at most three independent spatial components, hence $Y_n=0$ for $n\geq4$. Equation~\eqref{eq:HSW} then removes a denominator exactly in $d$ (using partial fractions if $X_n=0$). Three denominators suffice to all Laurent orders~\cite{Haug:2024yfi,Haug:2025sre}, and two through the finite term, since the three-denominator remainder is $2\eps\,y_3 I_3(6-2\eps)/(1-2\eps)$.

Unresolved reference momenta require integration in $d$ dimensions. Consider SIDIS, $\gamma^*(Q_\gamma)+p\to k_h+k_1+\cdots+k_m$, with the direction of the last parton integrated in the rest frame of the last pair. Momentum conservation bounds the spatial rank of the reference momenta $Q_\gamma,p,k_h,k_1,\ldots,k_{m-2}$ by $m$. Thus through next-to-next-to-next-to-leading order (N$^3$LO, $m=3$ at maximal real multiplicity), the Gram determinant vanishes beyond three denominators and the angular integrals reduce exactly to at most three. These are needed with masses and to high orders in $\eps$ because their coefficients multiply poles of the remaining integrations. At N$^4$LO, $Y_4$ can be nonzero when the unresolved momenta are not restricted to four dimensions. Dropping this evanescent Gram structure before the remaining integrations is not justified: suppression from extra-dimensional components can be compensated by infrared poles.

\section{Four and five denominators}
At four denominators we can sum the dimensional shifts before expanding in $\eps$. Equation~\eqref{eq:HSW} then gives the exact representation
\begin{equation}\label{eq:fourmain}
 I_{1111}=\sum_{i=1}^4x_{4,i}
 \Bigl[I_{111}^{(\bar i)}
 +\frac\pi2(1+2\eps)\,y_4\,T_i(\eps;y_4)\Bigr]
\end{equation}
at $d=4-2\eps$. Each $T_i$ is a twofold integral, finite at $\eps=0$~\EM{E}. In the massless case its coefficients follow from a recursion on GPL words with a fixed alphabet that contains the three- and four-vector Gram roots. With one mass, a rational parametrization makes the factors linear in the first integration variable, and the remaining letters are algebraic in the invariants. We obtain closed expressions at generic kinematics through $\eps^5$ without masses and $\eps^4$ with one mass (Table~\ref{tab:results}). Partial fractions reduce several masses to one~\cite{Lyubovitskij:2021ges,Wunder:2024btq,Haug:2024yfi,Ahmed:2024pxr,Ahmed:2025yrx}, and recurrence relations reduce higher powers to unit powers~\cite{Ahmed:2024pxr,Ahmed:2025yrx}.

A massless block grows from 10 distinct GPLs at $\eps^0$ to 2682 at $\eps^5$. Numerical GPL evaluation~\cite{Duhr:2019tlz,Bauer:2000cp,Vollinga:2004sn,Naterop:2019xaf} agrees with direct quadrature to $4\times10^{-16}$ at the one-mass benchmark in Table~\ref{tab:bench}; the finite terms reproduce Ref.~\cite{Ahmed:2025yrx}.

For five denominators we obtain the pole and finite term in closed form at generic zero- and one-mass kinematics, in GPLs of weight at most two; the poles agree with Eq.~\eqref{eq:pole}. At $O(\eps)$ the resummed five-denominator representation introduces new threefold integrals $V_j$~\EM{E}. We obtain the leading massless block in GPLs of weight three on the real branch specified in the Supplemental Material~\cite{Supplemental}. The higher coefficients also admit GPL representations. To avoid large expressions, we evaluate the finite blocks by quadrature and give numerical values through $\eps^3$ at two massless and two one-mass points. The leading genuine five-denominator remainder is $\frac43\eps\,y_5^2 I_5(8)+O(\eps^2)$, where the six-vertex volume is $I_5(8)=\frac32\pi\,\cJ_6(3;\mathcal Q)$. This provides an analytic check on the threefold blocks:
\begin{equation}\label{eq:fivecheck}
 \sum_i x_{5,i}\sum_{j\ne i}x_{4,j}^{(\bar i)}V_j^{(\bar i)}(0)
 =-2y_5\,\cJ_6(3;\mathcal Q).
\end{equation}

\begin{table}[tbp]
\caption{Orders supplied for unit powers at $d=4-2\eps$. The massless three-denominator master is known in GPLs to all orders~\cite{Haug:2025sre}. The leading massless threefold block at five denominators is also supplied in GPLs.}
\label{tab:results}
\begin{ruledtabular}
\begin{tabular}{clll}
$n$ & Masses & Orders supplied & Result\\
\hline
1, 2 & none, one & all & closed forms\\
3 & none & $\eps^{-1},\ldots,\eps^{6}$ & GPLs\\
3 & one & $\eps^{-1},\ldots,\eps^{5}$ & GPLs\\
4 & none & $\eps^{-1},\ldots,\eps^{5}$ & GPLs\\
4 & one & $\eps^{-1},\ldots,\eps^{4}$ & GPLs\\
5 & none, one & $\eps^{-1},\eps^{0}$ & GPLs\\
5 & none, one & $\eps^{1},\ldots,\eps^{3}$ & numerical (4 points)
\end{tabular}
\end{ruledtabular}
\end{table}

\section{Consequence for real emission}
\textit{Corollary: For a rational tree-level phase-space integrand with timelike or null angular reference momenta, a full solid-angle integration at fixed pair mass and outer momenta cannot generate functions beyond MPLs.} To see this, factor the phase space into successive two-particle phase spaces, fixing the last pair mass and the momenta outside that pair. In a squared tree amplitude the direction-dependent propagator denominators are affine linear in the unit decay direction. If they keep one sign on the sphere (allowing isolated collinear zeros), they can be rescaled to timelike or null reference vectors. With a measurement that leaves this direction unrestricted, the angular integration reduces term by term to Eq.~\eqref{eq:def}. Functions beyond MPLs may then be generated by the remaining energy, invariant-mass or outer angular integrations, as the elliptic three-massive-particle phase-space volume illustrates~\cite{Remiddi:2016gno}. They may also already be present in loop-corrected integrands, which need not have rational angular dependence.

\section{Conclusions}
We have determined the function class of the full solid-angle integrals for arbitrary multiplicity, masses, integer powers, and Laurent order, and established their general dimensional recurrence and collinear residue. This provides a constructive route to higher-order real-emission calculations without introducing functions beyond MPLs at this angular step. The SIDIS rank criterion explains why at most three angular denominators suffice through N$^3$LO, and why higher-multiplicity results are needed beyond it in general dimensionally regulated kinematics. Our four- and five-denominator libraries provide explicit examples of the constructive framework. Spacelike reference vectors, for which denominators can vanish inside the angular region, and restricted angular domains remain outside the theorem.

\section*{Acknowledgments}
The work of T.A. is supported by the Deutsche Forschungsgemeinschaft (DFG) through Research Unit FOR2926, \emph{Next Generation Perturbative QCD for Hadron Structure: Preparing for the Electron-Ion Collider}, project number 409651613. The work of S.M.H. is supported by the Academic Research Sabbatical Program (ARSP) of the University of Regensburg.

\begin{samepage}
The authors used Claude Opus 5.5 and OpenAI Codex (GPT-6.3) to check the derivations, implement and test the Mathematica routines, and improve the presentation of the draft manuscript. The authors take full responsibility for the manuscript's content.\par
\end{samepage}

\section*{Data availability}
The Supplemental Material~\cite{Supplemental} describes the endpoint subtraction and gives the technical derivations. The separate ancillary file \texttt{anc/AngularIntegrals.zip} contains the analytic and numerical results listed in Table~\ref{tab:results}, the Mathematica routines and the benchmark inputs. Extract all four files into one folder. Open \texttt{AngularIntegrals.nb} in Mathematica, evaluate the first cell in a fresh kernel and run any example.

\bibliography{main}

\clearpage
\onecolumngrid
\section*{End Matter}
\twocolumngrid

\emhead{A}{Face identity and onefold representation}Let $M$ be a symmetric $m\times m$ matrix, $c=M^{-1}\one$, $C=\one^Tc$ and $Q(x)=x^TMx$. The vector field $W=c-Cx$ is tangent to the plane $\one^Tx=1$ of the simplex, since $\one^TW=0$ there. Its divergence in this plane is $-(m-1)C$, and $W\cdot\nabla Q=2(1-CQ)$. Hence
\begin{equation}\label{eq:div}
 \divg\!\left(W\,Q^{1-a}\right)
 =2(1-a)Q^{-a}+(2a-m-1)\,C\,Q^{1-a}.
\end{equation}
The flux of $W$ through the face $x_i=0$ is $-c_i$ times the measure of that face. Integration over the simplex gives
\begin{multline}\label{eq:EMflux}
 2(1-a)\,\cJ_m(a;M)+(2a-m-1)\,C\,\cJ_m(a-1;M)\\
 =-\sum_{i=1}^m c_i\,\cJ_{m-1}(a-1;M_{\bar i}).
\end{multline}
At $a=(m+1)/2$ the second term vanishes, which is Eq.~\eqref{eq:face}. For $M(t)$ the matrix determinant lemma gives $M(t)x_n=L(t)\one$ and $\det M(t)=t^{n-1}\det P\,L(t)$, so all faces share the factor $1/L(t)$. Equation~\eqref{eq:onefold} is derived where the integrals converge and continued elsewhere~\cite{Supplemental}. For $n=1$, write $z=1-P_{11}$, $c=(d-1)/2$ and $H_c={}_2F_1(1/2,1;c;z)$. The series identity $(1-z)H_c=1-\frac{c-1/2}{c}zH_{c+1}$, with $I_1(d)=2\pi H_c/(d-3)$, proves Eq.~\eqref{eq:HSW}.

\emhead{B}{Recursion}For any linear form $h$ with nonnegative coefficients, not all zero,
\begin{equation}\label{eq:proj}
 \cJ_N(a;Q)=\int_{x_i\geq0}\!\dd^Nx\,\delta(1-h(x))\,
 (\one^Tx)^{2a-N}(x^TQx)^{-a}.
\end{equation}
With $f(\sigma)=F_N(Q_\sigma)$, the coefficients of Eq.~\eqref{eq:aux} are $A_{N,-1}=-f(0)$ and
\begin{equation}\label{eq:EMA}
 A_{N,k}(Q)=\frac{(-1)^k}{k!}\int_0^\infty\frac{\dd\sigma}{\sigma}\log^k\!\sigma\,
 \bigl[f(\sigma)-f(0)\theta(1-\sigma)\bigr],
\end{equation}
For Eq.~\eqref{eq:vertex} take $h=\sum_{i\leq N}x_i$ in Eq.~\eqref{eq:proj} and call the new parameter $\xi$. The quadratic form of $E_\mu(Q)+\sigma\one\one^T$ is $x^TQx+\sigma+(\mu+\sigma)(2\xi+\xi^2)$, and $\one^Tx=1+\xi$ has exponent $-1$ because $a_{N+1}=a_N$ for even $N$. The substitution $v=\sigma+(\mu+\sigma)(2\xi+\xi^2)$ gives $\dd\xi/(1+\xi)=\dd v/[2(\mu+v)]$ and thus Eq.~\eqref{eq:vertex}. If $g_\mu(\sigma)$ denotes its left-hand side, then $g_\mu'=-f/[2(\mu+\sigma)]$, and integration by parts in Eq.~\eqref{eq:EMA} for $k\geq1$ (or Eq.~\eqref{eq:vertex} at $\sigma=0$ for $k=0$) gives
\begin{equation}\label{eq:EMibp}
 -2A_{N+1,k-1}\bigl(E_\mu(Q)\bigr)=\frac{(-1)^k}{k!}\int_0^\infty\!\dd\sigma\,
 \frac{\log^k\!\sigma}{\mu+\sigma}\,f(\sigma).
\end{equation}
Since $\int_0^1\dd\sigma\,\log^k\!\sigma/(\mu+\sigma)=(-1)^{k+1}k!\,\Li_{k+1}(-1/\mu)$, the bracket of Eq.~\eqref{eq:rec} is Eq.~\eqref{eq:EMA} with $1/\sigma$ replaced by $1/(\mu+\sigma)$, and the limit $\mu\to0^+$ follows by dominated convergence, since $1/(\mu+\sigma)\leq1/\sigma$. For odd $N$, the substitution $\xi=u/(2\Lambda)$ in $\cJ_{N+1}(a_{N+1}+\delta;E_\Lambda(Q))$ shows that $2\Lambda$ times this integral tends to $\cJ_N(a_N+\delta;Q)/(a_N+\delta)$. Coefficient extraction commutes with this limit by a uniform bound~\cite{Supplemental}. The factor $1/(a_N+\delta)$ cancels against the shifted gamma factor in Eq.~\eqref{eq:aux}. The vertex at infinity in (i) has border entries $1/2$ and corner $0$: integrating the new parameter gives $\int_0^\infty\dd\xi\,(x^TQx+\xi)^{-m-1}=(x^TQx)^{-m}/m$. The exponent is raised by Eq.~\eqref{eq:EMflux} at $a+1$, with no division by $C$. For odd $N$ and $a=a_N+1+\delta$ the coefficient of the bulk term in Eq.~\eqref{eq:EMflux} is $2a-N-1=2\delta$, so the bulk integral enters one order later than the faces. This keeps the vertex count $n+2k+1$ of the main text valid for even $n$, where the transfer uses $N=n+1$ and a raised exponent.

\textit{Algebraic limits.} Let $\mathcal A_z$ denote the algebra generated by GPLs with algebraic data, multiple zeta values and $2\pi i$, over algebraic functions of $z$. Along an algebraic arc $t\to0^+$, a GPL with algebraic letters and endpoint admits a Puiseux-log expansion with coefficients in $\mathcal A_z$. To see this, regard its distinct letters, endpoint and basepoint as marked points on $\mathbb P^1$, using tangential regularization when needed. After a ramification $t=s^e$, the marked-point family approaches a boundary stratum of $\overline{\mathfrak M}_{0,r}$. Regularized boundary values are products of GPLs on the boundary factors, with multiple-zeta coefficients (Theorems~1.4 and 6.25 of Ref.~\cite{Brown:2009qja}, after relabeling the marked points); their cross ratios and tangent scales are algebraic in $z$. Branch changes contribute lower-weight GPLs and $2\pi i$~\cite{Zhao}.

Higher expansion coefficients follow inductively in the GPL weight: the total differential is a sum of lower-weight iterated integrals multiplied by $\dd\log$ of algebraic differences or cross ratios. Along the ramified arc these kernels have at most simple poles in $s$ and algebraic Taylor coefficients. Termwise integration of $s^p\log^\ell s$ therefore gives coefficients in $\mathcal A_z$, with the constant of integration fixed by the regularized boundary value. This proves closure also for higher Puiseux coefficients, not only boundary values. Algebraic prefactors have finite pole order and can be expanded likewise. Consequently every finite limit of the combined expression is its constant coefficient in $\mathcal A_z$. This applies to Eqs.~\eqref{eq:rec} and \eqref{eq:homog}, including the scaled odd-$N$ limit, and preserves the weight bound~\cite{Panzer:2014caa}.

\emhead{C}{Transfer, massless vectors and powers}Let $C_\lambda=\operatorname{diag}(1,\lambda,\ldots,\lambda)$ and $\mathcal Q_\lambda=C_\lambda^{-1}\mathcal Q\,C_\lambda^{-1}$. Equation~\eqref{eq:proj} with $h=x_0$ and $x_a=\lambda u_a$ gives
\begin{equation}\label{eq:homog}
 \lambda^{-n}\cJ_{n+1}(b;\mathcal Q_\lambda)
 =\int_{\mathbb R_+^n}\!\dd^nu\,(1+\lambda U)^{2b-n-1}F(u)^{-b},
\end{equation}
with $U=\sum_au_a$. For massive vectors $F(u)\geq c\,(1+U)^2$ with $c>0$. For an integer $b_0\geq\lfloor n/2\rfloor+1$ and $b=b_0-\eps$, the integrand is then dominated uniformly in $\lambda\leq1$ on a small disc in $\eps$. Thus the coefficients of the orthant integral are limits of those of the simplex expression; the gamma ratio in Eq.~\eqref{eq:Euler} is a polynomial in $\eps$. Near a massless direction of total power $J_a$, the angular integrand times the measure is bounded by $\theta^{d_0-3-2J_a-2\operatorname{Re}\eps}\dd\theta$, uniformly as $\boldsymbol\beta_a\to\rho\boldsymbol\beta_a$ with $\rho\uparrow1$. For even $d_0>2\max_aJ_a+2$ the massless limit commutes with the expansion in $\eps$ by Cauchy's formula. For powers, replace $p_i$ by $w_i=(a_i,\boldsymbol\beta_i)$; then
\begin{equation}\label{eq:EMpowers}
 I^{(w)}_{j_1\ldots j_n}(d)
 =\prod_{i=1}^n\frac{(-\partial_{a_i})^{j_i-1}}{(j_i-1)!}\,
 I^{(w)}_{1\ldots1}(d),\qquad j_i\geq1.
\end{equation}
The differentiated recurrence descends from a dimension large enough for all raised powers. Coincident null directions are merged first. For a single null vector, a beta integral gives $I_j$ for any power~\cite{Somogyi:2011ir}. For $n\geq2$, a singular $P$ gives a linear relation among the denominators, and partial fractions then remove one of them. Numerators reduce by tensor reduction on the spatial span of the denominators. The Supplemental Material gives these steps in detail~\cite{Supplemental}.

\emhead{D}{Cut identity}For $n$ massive reference vectors, choose $R=(2\sqrt2,\boldsymbol0)$, $r_i=(\sqrt2,\boldsymbol\beta_i)$, and the propagators $D_0=k^2-1$, $D_1=(k-R)^2-1$, $D_{i+1}=(k-r_i)^2-P_{ii}$, with $s=R^2=8$ and $\mathcal L_N^{(d)}=(-1)^Ne^{\gamma_E\eps}(i\pi^{d/2})^{-1}\int\dd^dk\prod_a(D_a+i0)^{-1}$. Cutting $D_0$ and $D_1$ fixes $k=(\sqrt2,\hat{\boldsymbol k})$, and each of the $n$ remaining denominators equals $-2\,p_i\cdot(1,\hat{\boldsymbol k})$. Integrating the two delta functions gives
\begin{multline}\label{eq:EMcut}
 \int\dd^dk\,\delta^+(k^2-1)\,\delta^+\bigl((R-k)^2-1\bigr)
 \prod_{i}D_{i+1}^{-1}\\
 =\frac{(-2)^{-n}}{8\sqrt2}\,\Omega_{d-3}\,I_n(d),
\end{multline}
which with the normalization of $\mathcal L_N^{(d)}$ is Eq.~\eqref{eq:exactcut}. The matrix of the propagators, $Q_{ab}=[m_a^2+m_b^2-(r_a-r_b)^2]/2$, is
\begin{equation}\label{eq:Qcut}
 Q_{\rm cut}=\begin{pmatrix}1&-3&0\\-3&1&0\\0&0&P\end{pmatrix}.
\end{equation}
The other channels are below threshold, $r_i^2=1+P_{ii}<(1+\sqrt{P_{ii}})^2$ and $(r_i-r_j)^2\leq0$, and the uncut denominators are negative on the cut. A null vector saturates the first bound, $r_i^2=(1+\sqrt{P_{ii}})^2=1$. Anomalous thresholds are absent~\cite{Supplemental}. Finally, $Q_{\rm cut}^{-1}\one=(-\frac12,-\frac12,x_n)$ and $\one^TQ_{\rm cut}^{-1}\one=y_n$, and a pinched cut line has no discontinuity in $s$. The discontinuity of the one-loop dimensional recurrence, taken term by term with these coefficients, is therefore Eq.~\eqref{eq:HSW}; the Supplemental Material tracks the normalization factors~\cite{Supplemental}.

\begin{table}[tbp]
\caption{Coefficients $c_k$ of $I_{1111}=\sum_kc_k\eps^k$. The off-diagonal entries of $P$ in lexicographic order are $(0.9,0.8,0.7,0.6,0.7,0.8)$. The diagonal is zero in the first column. In the second we set $P_{11}=0.44$. The spatial Gram determinants are $0.6728$ and $0.33928$, respectively (generic dimensionally continued kinematics).}
\label{tab:bench}
\begin{ruledtabular}
\begin{tabular}{crr}
$k$ & No mass & One mass\\
\hline
$-1$ & $-30.73990828$ & $-24.50658952$\\
$0$ & $-21.35740412$ & $-16.44295299$\\
$1$ & $45.42042953$ & $31.81851551$\\
$2$ & $222.8913491$ & $158.9430757$\\
$3$ & $606.9758507$ & $433.4103549$\\
$4$ & $1391.889364$ & $993.9956377$\\
$5$ & $2970.152964$ &
\end{tabular}
\end{ruledtabular}
\end{table}

\emhead{E}{Four- and five-denominator blocks}Iterating Eq.~\eqref{eq:HSW} at four denominators and summing the resulting geometric series in $y_4$ gives Eq.~\eqref{eq:fourmain}. For a face of massless vectors, labeled 1, 2, 3, the block is
\begin{equation}\label{eq:T0}
 T_i=\int_0^1\!\!\dd x\,\dd y\,
 \frac{w^{-\eps}}
 {[\mathcal D(1-y)+\frac12P_{13}(1-x)y]\,(1+y_4w)},
\end{equation}
with $\mathcal D=(1-x+P_{12}x/2)(1-x+P_{23}x/2)$ and $w=(1-x)(1-y)$. If vector 1 of the face is massive,
\begin{equation}\label{eq:T1}
 T_i=\Bigl(\frac{P_{11}}4\Bigr)^{1-\eps}\!\!\int_0^1\!\!\dd a\,\dd b\,
 \frac{(1-a)^{1-2\eps}(1-b)^{-\eps}N^{\eps}}
 {E\,[N+\frac14y_4P_{11}(1-a)^2(1-b)]},
\end{equation}
with $N=a(1-b)+\frac12P_{12}ab(1-a)+\frac14P_{11}(1-a)^2$ and $E=\frac14P_{11}(1-a)(1-b+\frac12P_{23}b)+\frac12P_{13}a(1-b)$; here $w=P_{11}(1-a)^2(1-b)/(4N)$. With five denominators the same steps give
\begin{equation}\label{eq:five}
 I_{11111}=\sum_{i=1}^5x_{5,i}\Bigl[I_{1111}^{(\bar i)}
 +\pi(1+\eps)\,y_5\sum_{j}x_{4,j}^{(\bar i)}\bigl(T_j+\mathcal P\,V_j\bigr)\Bigr]
\end{equation}
at $d=4-2\eps$, with $\mathcal P=\Gamma(\frac12-\eps)/[\Gamma(-\eps)\Gamma(\frac12)]$ and the Gram data and blocks of the four vectors without $i$. The block $V_j$ is obtained from $T_j$ by replacing $1/(1+y_4w)$ with $-2y_5w\int_0^1\dd s\,(1-s^2)^{-\eps}/[(1+y_4w)(1+y_5(1-s^2)w)]$. Two shifts of Eq.~\eqref{eq:HSW} give the leading five-denominator remainder, which implies Eq.~\eqref{eq:fivecheck}. Table~\ref{tab:bench} lists benchmark coefficients.

\ifappendSM
\def\InAngularLetter{}
\ifdefined\InAngularLetter
  \clearpage
  \onecolumngrid
  \hypertarget{sm:start}{}\section*{Supplemental Material}
  \renewcommand{\heading}[1]{\section*{#1}}
  \newcommand{\LetterEq}[2]{Eq.~\eqref{#1} of the Letter}
\else
\documentclass[aps,prl,onecolumn,10pt,superscriptaddress,nofootinbib,floatfix]{revtex4-2}
\usepackage[T1]{fontenc}
\usepackage{lmodern}
\ifdefined\pdfgentounicode
  \input{glyphtounicode}
  \pdfgentounicode=1
\fi
\usepackage{amsmath,amssymb,mathtools}
\usepackage{bm}
\usepackage[dvipsnames]{xcolor}
\usepackage{verbatim}
\usepackage[colorlinks=true,linkcolor=blue!60!black,citecolor=blue!60!black,urlcolor=blue!60!black]{hyperref}
\setlength{\emergencystretch}{1.5em}
\def\LetterTitle{Angular Phase-Space Integrals Are Multiple Polylogarithms}
\hypersetup{pdftitle={Supplemental Material for \LetterTitle},
 pdfauthor={Taushif Ahmed, Syed Mehedi Hasan, Andreas Rapakoulias}}
\newcommand{\eps}{\epsilon}
\newcommand{\dd}{\mathrm d}
\newcommand{\one}{\boldsymbol 1}
\newcommand{\cJ}{\mathcal J}
\newcommand{\Li}{\operatorname{Li}}
\newcommand{\heading}[1]{\section*{#1}}
\newcommand{\LetterEq}[2]{Eq.~(#2) of the Letter}
\begin{document}
\title{\texorpdfstring{Supplemental Material for\\[3pt]
\large\textit{\LetterTitle}}{Supplemental Material for \LetterTitle}}
\author{Taushif Ahmed}
\affiliation{Institute for Theoretical Physics, University of Regensburg, 93040 Regensburg, Germany}
\author{Syed Mehedi Hasan}
\affiliation{Institute for Theoretical Physics, University of Regensburg, 93040 Regensburg, Germany}
\author{Andreas Rapakoulias}
\affiliation{Department of Physics, Southern Methodist University, Dallas, TX 75275, USA}
\affiliation{Institute for Theoretical Physics, University of Regensburg, 93040 Regensburg, Germany}
\maketitle
\setlength{\abovedisplayskip}{7pt plus 2pt minus 3pt}
\setlength{\belowdisplayskip}{7pt plus 2pt minus 3pt}
\fi

\begin{center}
  {\large\bfseries Endpoint behaviour of angular integrals and extraction of singular factors}
\end{center}
\newcommand{\avg}[1]{\big\langle #1\big\rangle_{S}}
\newcommand{\code}[1]{\texttt{#1}}
\setcounter{equation}{0}
\renewcommand{\theHequation}{S\arabic{equation}}
\renewcommand{\theequation}{S\arabic{equation}}

\heading{The problem}
Let the scalar products $P_{ab}$ depend on a variable $t$ to be integrated from zero to one. For instance, $t$ may be an energy fraction with a soft limit at zero. Two massless directions becoming collinear can give an angular factor $t^{-1-\eps}$. Expanding this power in $\eps$ gives terms $\log^k t/t$ that cannot be integrated down to zero. We show how to read off the power of $t$ and its coefficient at fixed $\eps$, and how to use them in the remaining integration.

We use $d=4-2\eps$, $q=(1,\hat{\boldsymbol q})$ with $\hat{\boldsymbol q}^{\,2}=1$, and $p_a=(1,\boldsymbol\beta_a)$ with $|\boldsymbol\beta_a|\leq1$. Thus
\begin{align}
 P_{ab}&=p_a\cdot p_b=1-\boldsymbol\beta_a\cdot\boldsymbol\beta_b,\qquad
 D_a=p_a\cdot q,\nonumber\\
 I_{\boldsymbol j}(P;\eps)&=\frac{1}{\Omega_{d-3}}\int\dd\Omega_{d-1}(q)
 \prod_{a=1}^n D_a^{-j_a}.
 \label{def}
\end{align}
Here $\Omega_m=2\pi^{m/2}/\Gamma(m/2)$ and the integration covers the full sphere. We take positive integer powers $j_a$. A massless direction has $P_{aa}=0$.

\heading{Which power to extract}
Consider first $I_{111}$ with
\begin{equation}\label{point}
 P(t)=\begin{pmatrix}0&2t&1\\2t&0&1\\1&1&0\end{pmatrix}.
\end{equation}
Since $P_{12}=1-\cos\theta_{12}$, the angle between the first two directions is of order $\sqrt t$. In the cone of this size about their common direction, $D_1$ and $D_2$ are of order $t$, whereas $D_3\to1$. The measure scales as $(\sqrt t)^{d-2}=t^{1-\eps}$. Dividing by $t^2$ gives $t^{-1-\eps}$. Squaring the first denominator changes the power to $t^{-2-\eps}$.

Let $S$ be the set of directions approaching a common null vector. For $a,b\in S$, $s\notin S$ and $\tau=t^r$ with $r$ a positive integer, take
\begin{equation}\label{scales}
 P_{ab}=\tau(M_{ab}+O(t)),\qquad P_{as}\to L_s>0.
\end{equation}
Within $S$ all nonzero products vanish at this one rate, with $M_{ab}>0$. The other directions remain separated. With $\lambda=(d-2)/2=1-\eps$ and $J=\sum_{a\in S}j_a$, the cone supplies $\tau^\lambda$ from the measure and $\tau^{-J}$ from the denominators. Thus for generic $\eps$ near zero,
\begin{equation}\label{split}
 I_{\boldsymbol j}=A(t,\eps)+t^\alpha B(t,\eps),\qquad
 \alpha=r(\lambda-J).
\end{equation}
Here $A$ comes from angles of order one and $B$ from the cone. To find $A(0,\eps)$ set $t=0$ and add the powers of coincident denominators, first at sufficiently large $d$ and then by analytic continuation.

\heading{The coefficient at all orders in \texorpdfstring{\(\eps\)}{epsilon}}
Set $p(x)=\sum_{a\in S}x_a p_a$. Then $\prod_{a\in S}D_a^{-j_a}=\avg{[p(x)\cdot q]^{-J}}$, where
\begin{equation}\label{average}
 \avg{f}=\frac{\Gamma(J)}{\prod_{a\in S}\Gamma(j_a)}
 \int_\Delta\!\dd x\, f(x)\prod_{a\in S}x_a^{j_a-1}.
\end{equation}
The simplex $\Delta$ has $x_a\geq0$ and $\sum_{a\in S}x_a=1$, with one variable eliminated using this constraint. The identity follows by writing $D^{-j}=\int_0^\infty \dd u\,u^{j-1}e^{-uD}/\Gamma(j)$ for each factor and setting $x_a=u_a/\sum_{b\in S}u_b$.

Now $p(x)^2\simeq\tau w$ with $w=x^TMx$. At a small angle $\theta$ to the spatial part of $p(x)$,
\begin{equation*}
 p(x)\cdot q=1-\sqrt{1-p(x)^2}\cos\theta
 \simeq \tfrac12(\theta^2+\tau w).
\end{equation*}
The other denominators tend to $L_s$. The polar measure is $\Omega_{d-2}\sin^{2\lambda-1}\theta\,\dd\theta$. Using $\sin\theta\simeq\theta$ and $\theta^2=\tau w u$ gives
\begin{equation*}
 \int_0^\infty\!\frac{2^J\theta^{2\lambda-1}\dd\theta}{(\theta^2+\tau w)^J}
 =2^{J-1}(\tau w)^{\lambda-J}\mathrm B(\lambda,J-\lambda).
\end{equation*}
It follows that
\begin{align}
 B(0,\eps)&=K_J\avg{w^{\lambda-J}}
 \prod_{s\notin S}L_s^{-j_s},\label{coef}\\
 K_J&=\frac{\Omega_{d-2}}{\Omega_{d-3}}\,2^{J-1}
 \mathrm B(\lambda,J-\lambda).\nonumber
\end{align}
Here $\mathrm B(a,b)=\Gamma(a)\Gamma(b)/\Gamma(a+b)$ is the beta function. Extending the upper limit to infinity changes only terms analytic in $\tau$, since the added tail can be expanded at fixed nonzero angle. All integrals are defined by analytic continuation in $\eps$. At fixed $\theta/\sqrt{\tau}$ the angular average removes odd powers of the transverse displacement. For analytic $P(t)$ the resulting expansion of $B$ is in integer powers of $t$, as is the expansion of $A$ at fixed angle.

\heading{Three cases covered by the notebook}
For an isolated pair of null directions $a,b$ with $P_{ab}\sim c\,t^r$, $w=2cx(1-x)$ and Eq.~\eqref{average} gives
\begin{equation}\label{pair}
 \avg{w^{\lambda-J}}=(2c)^{\lambda-J}
 \frac{\mathrm B(\lambda-j_a,\lambda-j_b)}{\mathrm B(j_a,j_b)} .
\end{equation}
For one vanishing mass $P_{aa}\sim c\,t^r$, $J=j_a$ and $w=c$. A unit power thus gives $t^{-r\eps}$. If all directions coalesce at one rate, $J=\sum_a j_a$ and Eq.~\eqref{coef} leaves a simplex integral. See also Refs.~\cite{Wunder:2024btq,Smirnov:2024pbj,Haug:2025sre}. Different rates within $S$ can require several powers of $t$ and lie outside Eq.~\eqref{scales}.

\heading{The remaining integration}
Let the integrand be
\begin{equation}\label{weighted}
 F(t)=t^\rho h(t) I_{\boldsymbol j}(P(t);\eps),
\end{equation}
where $h$ is smooth at zero and $\rho$ may depend on $\eps$. Collect all explicit powers of $t$ in $\rho$. For the cone in Eq.~\eqref{split} write $t^e g(t)=t^{\rho+\alpha}h(t)B(t,\eps)$. In particular,
\begin{equation}\label{leading}
 e=\rho+\alpha,\qquad g_0=h(0)B(0,\eps).
\end{equation}
For $e=-1+b\eps$ with $b\ne0$, subtract $g_0t^e$ from $F$ before expanding in $\eps$. Its integral is $g_0/(b\eps)$. The sign follows from $\int_0^1t^e\dd t=1/(1+e)$, continued from $\operatorname{Re}e>-1$.

For higher powers let $g_k=g^{(k)}(0)/k!$ and choose the smallest integer $N\geq0$ with $e|_{\eps=0}+N>-1$. The subtraction and its integral are
\begin{equation}\label{subtr}
 T=\sum_{k=0}^{N-1}g_k t^{e+k},\quad
 \int_0^1\!T\,\dd t=\sum_{k=0}^{N-1}\frac{g_k}{1+e+k}.
\end{equation}
Apply the same rule to the first term of Eq.~\eqref{split} with $e=\rho$ and $g=hA$. An exponent identically equal to $-1$ needs a further regulator. At the upper endpoint use $1-t$ in place of $t$. Subtract all such terms from $F$, expand the remainder under the integral, and add back the integrated terms.

\heading{Mathematica example}
Unpack the four files together. In a fresh kernel evaluate the first cell of \code{AngularIntegrals.nb}. For Eq.~\eqref{point} with weight $t^{-\eps}$ enter
\begin{verbatim}
p = {{0, 2 t, 1}, {2 t, 0, 1}, {1, 1, 0}};
s = AngularSoft[p, {1,1,1}, {t,0}, -eps];
\end{verbatim}
Supply $P(t)$, the list of powers, the endpoint and $\rho$ (zero by default). Enter the full scalar products as exact rational functions regular at the endpoint. With $S=\{1,2\}$, $c=2$ and $L_3=1$, use $\mathrm B(u,u)=2^{1-2u}\mathrm B(u,\tfrac12)$ in Eqs.~\eqref{coef} and \eqref{pair} to obtain
\begin{equation}\label{c0}
 B(0,\eps)=-\frac{\pi}{\eps}\Gamma(1-\eps)\Gamma(1+\eps)
 \equiv C(\eps).
\end{equation}
Read each entry by name, e.g.\ \code{s["Moment"]}. The table uses $B_0=B(0,\eps)$ and $e=\rho+\alpha$.
\begin{center}
\setlength{\tabcolsep}{6pt}
\begin{tabular}{@{}lll@{}}
\hline\hline
Entry & Definition & Eq.~\eqref{point}, $\rho=-\eps$\\
\hline
\code{"AngularFactor"}  & $t^\alpha$ & $t^{-1-\eps}$\\
\code{"Coefficient"}    & $B_0$ & $C(\eps)$\\
\code{"CombinedFactor"} & $t^e$ & $t^{-1-2\eps}$\\
\code{"LeadingTerm"}    & $B_0t^e$ & $C(\eps)t^{-1-2\eps}$\\
\code{"Moment"}         & $B_0/(1+e)$ & $-C(\eps)/(2\eps)$\\
\code{"TermsNeeded"}    & $N$ & $1$\\
\hline\hline
\end{tabular}
\end{center}
Multiply \code{"LeadingTerm"} and \code{"Moment"} by $h(0)$. Both already include the radial power. If present, \code{s["Hard"]} gives the same entries for $A$.

For \code{\{2,1,1\}}, $e=-2-2\eps$ and \code{"TermsNeeded"} gives $2$. The routine supplies $B(0,\eps)$. One also needs $g_1=h'(0)B(0,\eps)+h(0)\partial_t B(0,\eps)$. Obtain the derivative by expanding the measure and denominators one order further at fixed $\theta/\sqrt{\tau}$ before the angular integration. For a uniform collapse the routine returns Eq.~\eqref{coef} as a simplex integral.

\heading{An example with two endpoints}
Consider $R_2(1,1,1)$ at next-to-next-to-leading order in semi-inclusive deep-inelastic scattering~\cite{Ahmed:2024owh}. Fix the observed parton's momentum fraction $0<z'<1$. With $M$ the invariant mass of the unobserved pair, integrate $z=1-M^2/M_{\max}^2$ from zero to one. Up to an overall factor,
\begin{align}
 F(z)&=\frac{z^{-\eps}(1-z)^{-1-\eps}}{D(z)}
 I_{11}(P(z);\eps),\label{sidis}\\
 D(z)&=z'+z(1-z'),\quad P_{12}(z)=\frac{2z}{D(z)},\nonumber
\end{align}
with $P_{11}=P_{22}=0$. At zero the two null vectors become collinear with $c=2/z'$. The angular coefficient is $C(\eps)(z')^{1+\eps}$. The smooth part of the weight is $(1-z)^{-1-\eps}/D(z)$, so $h(0)=1/z'$. At $z=1$ the vectors are back to back. Then $D_1D_2=\sin^2\theta$, so $I_{11}=(\Omega_{d-2}/\Omega_{d-3})\mathrm B(-\eps,\tfrac12)=-\pi/\eps$. The weight alone supplies $(1-z)^{-1-\eps}$ as $z^{-\eps}/D(z)\to1$. Thus
\begin{align}
 T_0(z)&=C(\eps)(z')^\eps z^{-1-2\eps},\nonumber\\
 T_1(z)&=-\frac{\pi}{\eps}(1-z)^{-1-\eps}.\label{terms}
\end{align}
Write \code{zp} for $z'$. For this null pair of unit powers pass $P_{12}$ alone.
\begin{verbatim}
prod12 = 2 z/(zp + z (1-zp));
s0 = AngularSoft[prod12, {z,0}, -eps];
s1 = AngularSoft[prod12, {z,1}, -1-eps];
T0 = s0["LeadingTerm"]/zp;
T1 = s1["LeadingTerm"];
Refine[s0["Moment"]/zp+s1["Moment"],0<zp<1]
\end{verbatim}
The last line adds back the two integrals in
\begin{equation}\label{result}
 \int_0^1\!\dd z\, F(z)
 =\int_0^1\!\dd z\, [F(z)-T_0(z)-T_1(z)]
 -\frac{C(\eps)(z')^\eps}{2\eps}+\frac{\pi}{\eps^2}.
\end{equation}
Each Laurent coefficient in brackets is integrable at both endpoints.

\vspace{12pt}
\begin{center}
  {\large\bfseries Technical details of the proofs and the four- and five-denominator representations}
\end{center}
\heading{Conventions}
This part collects technical steps behind the proofs in the Letter and derives its four- and five-denominator representations. It can be read on its own. We use $d=4-2\eps$, a null vector $q=(1,\hat{\boldsymbol q})$ and reference vectors $p_a=(1,\boldsymbol\beta_a)$ with $|\boldsymbol\beta_a|\leq1$. The angular integrals are
\begin{align}
 P_{ab}&=p_a\cdot p_b=1-\boldsymbol\beta_a\cdot\boldsymbol\beta_b,\nonumber\\
 I_{j_1\ldots j_n}(P;\eps)&=\frac1{\Omega_{d-3}}
 \int\dd\Omega_{d-1}(q)\prod_{a=1}^n(p_a\cdot q)^{-j_a},
 \label{S:def}
\end{align}
over the full solid angle, with $\Omega_D=2\pi^{D/2}/\Gamma(D/2)$. A reference vector is massive if $P_{aa}>0$ and massless if $P_{aa}=0$. For unit powers we write $I_n(d)$, and $I_{n-1}^{(\bar i)}$ for the integral without $p_i$; a barred index always removes a vector. Let $\one$ be the column of ones and
\begin{equation}\label{S:XY}
 X_n=(-1)^{n-1}\det P,\qquad Y_n=\det(\one\one^T-P),
\end{equation}
with $x_n=P^{-1}\one$ and $y_n=Y_n/X_n$ for $X_n\neq0$. The dimensional recurrence proved in the Letter is
\begin{equation}\label{S:rec}
 I_n(d)=\sum_{i=1}^n x_{n,i}\,I_{n-1}^{(\bar i)}(d)
 +\frac{n+1-d}{d-3}\,y_n\,I_n(d+2).
\end{equation}
Simplex integrals of a symmetric $m\times m$ matrix $M$ are
\begin{equation}\label{S:simplex}
 \cJ_m(a;M)=\int_\Delta\dd x\,(x^TMx)^{-a},
\end{equation}
on $\Delta=\{x_a\geq0,\ \one^Tx=1\}$ with $\dd x=\prod_a\dd x_a\,\delta(1-\one^Tx)$. With $c=M^{-1}\one$, $C=\one^Tc$ and $M_{\bar i}$ the matrix without row and column $i$, they obey the flux identity
\begin{equation}\label{S:flux}
 2(1-a)\,\cJ_m(a;M)+(2a-m-1)\,C\,\cJ_m(a-1;M)
 =-\sum_{i=1}^m c_i\,\cJ_{m-1}(a-1;M_{\bar i}).
\end{equation}

\heading{Onefold representation}
For $n\geq2$, let $M(t)=(1-t)\one\one^T+tP$ and $L(t)=1+y_n(1-t)$. The Letter derives
\begin{equation}\label{S:onefold}
 I_n(d)=K_n(d)\int_0^1\dd t\,w_d(t)\,
 \frac{\sum_i x_{n,i}\Phi_i(t)}{L(t)},
\end{equation}
with the face kernels $\Phi_i(t)=\cJ_{n-1}((n-1)/2;M_{\bar i}(t))$, the measure $w_d(t)=t^{n/2-1}(1-t)^{(d-3-n)/2}$ and
\begin{equation}\label{S:Kn}
 K_n(d)=\frac{2\pi\Gamma(n-1)}{d-3}\,
 \frac{\Gamma((d-1)/2)}{\Gamma(n/2)\Gamma((d-1-n)/2)}.
\end{equation}
Equation~\eqref{S:onefold} holds for $\operatorname{Re}d>n+1$ with massive vectors, and for $\operatorname{Re}d>\max(n+1,4)$ with distinct massless ones; elsewhere it is defined by continuation. Physical vectors with invertible $P$ have $L>0$. At an exceptional zero of $L$ in continued kinematics the original simplex expression, rather than individual face terms, defines the continuation.

\heading{Reflection formula and recursion for odd \texorpdfstring{\(N\)}{N}}
For $N\geq2$ and a symmetric $N\times N$ matrix $Q$ whose quadratic form has positive real part on the simplex, set $a_N=\lfloor N/2\rfloor$, $F_N(Q)=\Gamma(a_N)\cJ_N(a_N;Q)$ and $Q_\sigma=Q+\sigma\one\one^T$. For $-a_N<\operatorname{Re}\delta<0$ the auxiliary-mass representation is
\begin{equation}\label{S:aux}
 \int_0^\infty\!\!\dd\sigma\,\sigma^{-1-\delta}F_N(Q_\sigma)
 =\Gamma(-\delta)\Gamma(a_N+\delta)\cJ_N(a_N+\delta;Q),
\end{equation}
and $A_{N,k}(Q)$ denotes the coefficient of $\delta^k$ in the expansion of its left-hand side at $\delta=0$. The reflection formula then gives, with $(z)_r=\Gamma(z+r)/\Gamma(z)$,
\begin{equation}\label{S:refl}
 \cJ_N(a_N+\delta;Q)=-\frac{\sin\pi\delta}{\pi\,(1+\delta)_{a_N-1}}
 \sum_{k\geq-1}A_{N,k}(Q)\,\delta^k .
\end{equation}
Let $E_\Lambda(Q)$ be the matrix $Q$ with one more row and column, all of whose new entries equal $\Lambda$, and let $\xi$ be the Feynman parameter of the new vertex. Use projective coordinates with $\sum_{i=1}^{N}x_i=1$ on the original vertices and $0\leq\xi<\infty$. For odd $N$, the substitution $\xi=u/(2\Lambda)$ in $\cJ_{N+1}(a_{N+1}+\delta;E_\Lambda(Q))$ shows that $2\Lambda$ times this integral tends to $\cJ_N(a_N+\delta;Q)/(a_N+\delta)$ as $\Lambda\to\infty$. For $N=2m+1\geq3$, after this substitution the integrand is proportional to
\begin{equation}\label{S:oddN}
 \Bigl(1+\frac u{2\Lambda}\Bigr)^{2\delta}
 \Bigl[x^TQx+u+\frac{u^2}{4\Lambda}\Bigr]^{-m-1-\delta}.
\end{equation}
It is bounded by an integrable power of $1+u$ on a sufficiently small disc in $\delta$, so coefficient extraction commutes with the limit.

\heading{Transfer to the angular integral}
The symmetric Euler representation of the angular integral has the integrand $F(u)^{-(d-2)/2}$ on $u\in\mathbb R_+^n$, with $F(u)=1+\sum_au_a+\tfrac14u^TPu$. This polynomial is the quadratic form of
\begin{equation}\label{S:Qframe}
 \mathcal Q=\begin{pmatrix}1&\frac12\one^T\\[2pt] \frac12\one&\frac14P\end{pmatrix}
\end{equation}
at $x=(1,u)$; $\mathcal Q$ is the Gram matrix of the frame vector $(1,\boldsymbol 0)$ and the vectors $p_a/2$. Fix the frame parameter $x_0=1$ and put $x_a=\lambda u_a$ for $a\geq1$. With $C_\lambda=\operatorname{diag}(1,\lambda,\ldots,\lambda)$, $\mathcal Q_\lambda=C_\lambda^{-1}\mathcal Q\,C_\lambda^{-1}$ and $U=\sum_au_a$,
\begin{equation}\label{S:homog}
 \lambda^{-n}\cJ_{n+1}(b;\mathcal Q_\lambda)
 =\int_{\mathbb R_+^n}\!\dd^nu\,(1+\lambda U)^{2b-n-1}F(u)^{-b}.
\end{equation}
For massive vectors $F(u)\geq c\,(1+U)^2$ with $c>0$. Take an integer $b_0\geq\lfloor n/2\rfloor+1$ and $b=b_0-\eps$. Choosing $0<\eta<\min(1/2,(2b_0-n)/2)$, the integrand is bounded by a constant times $(1+U)^{-\min(n+1,2b_0-2\eta)}$, uniformly in $\lambda\leq1$ on a small disc in $\eps$. The Laurent coefficients of the orthant integral are therefore the limits $\lambda\to0$ of those of the simplex expression.

\heading{Powers, singular Gram matrices and numerators}
For positive integer powers, replace $p_i$ by $w_i=(a_i,\boldsymbol\beta_i)$; then
\begin{equation}\label{S:powers}
 I^{(w)}_{j_1\ldots j_n}(d)
 =\prod_{i=1}^n\frac{(-\partial_{a_i})^{j_i-1}}{(j_i-1)!}\,
 I^{(w)}_{1\ldots1}(d),\qquad j_i\geq1.
\end{equation}
Apply Eq.~\eqref{S:rec} to the normalized $w_i/a_i$ and restore the overall $\prod_i a_i^{-1}$ before differentiating. Derivatives hitting coefficients lower the total denominator power, while face terms have lower multiplicity; the differentiated recurrence descends from a dimension large enough for all raised powers. Coincident null directions are merged first. For a single null vector, setting $u=(1-\cos\theta)/2$ in the polar integral gives $I_j=2^{-j}I_0 B(b-j,b)/B(b,b)$ with $b=(d-2)/2$~\cite{Somogyi:2011ir}. For singular $P$ with a timelike span, $\sum_i c_i p_i=0$ gives
\begin{equation}\label{S:pf}
 1=-\sum_{i\ne k}\frac{c_i\,(p_i\cdot q)}{c_k\,(p_k\cdot q)},\qquad c_k\neq0.
\end{equation}
Repeated use lowers the sum of positive powers away from $k$ until a denominator is pinched. This terminates by induction on multiplicity (and, within nonsingular families, total power).

For numerators, project onto the spatial span of the denominators. Parallel contractions are linear combinations of denominators and constants; transverse even moments give polynomials in the squared transverse length with rational coefficients in $d$ and Gram data, and odd moments vanish. Reduce these polynomials before continuing in $d$.

\heading{Thresholds and normalization of the cut}
For $n$ massive reference vectors, let $R=(2\sqrt2,\boldsymbol0)$, $r_i=(\sqrt2,\boldsymbol\beta_i)$, $D_0=k^2-1$, $D_1=(k-R)^2-1$ and $D_{i+1}=(k-r_i)^2-P_{ii}$. The one-loop integral with these $N=n+2$ propagators, in the normalization $\mathcal L_N^{(d)}=(-1)^Ne^{\gamma_E\eps}(i\pi^{d/2})^{-1}\int\dd^dk\prod_a(D_a+i0)^{-1}$, has the propagator matrix
\begin{equation}\label{S:Qcut}
 Q_{\rm cut}=\begin{pmatrix}1&-3&0\\-3&1&0\\0&0&P\end{pmatrix},
\end{equation}
and its discontinuity in $s=R^2$ at $s=8$ is proportional to $I_n(d)$ (\LetterEq{eq:exactcut}{17}). The other channels are below threshold, $r_i^2=1+P_{ii}<(1+\sqrt{P_{ii}})^2$ and $(r_i-r_j)^2\leq0$, and the uncut denominators are negative on the cut. No positive-parameter Landau solution involving an uncut line exists here: its active submatrix of $P$ would annihilate a nonzero nonnegative vector, impossible for strictly positive entries. The remaining cut-line submatrix is nonsingular at $s=8$. A pinched cut line has no discontinuity in $s$.

For $N=n+2$ the one-loop dimensional recurrence has pinching coefficient $c_a/2$ and shifted coefficient $(N-d-1)B/2$, with $c=Q_{\rm cut}^{-1}\one=(-\frac12,-\frac12,x_n)$ and $B=\one^Tc=y_n$. If $\eps=(4-d)/2$ shifts with $d$, the latter also carries $e^{\gamma_E}$. The cut normalization ratios are $2$ for a pinch and $2e^{-\gamma_E}/(d-3)$ for the shift, which reproduces Eq.~\eqref{S:rec}.

\heading{Resummed four- and five-denominator integrals}
Successive beta integrals in the Mellin--Barnes representation give the three-denominator integral of massless vectors 1, 2, 3 in $4+2k-2\eps$ dimensions, $k\geq1$, as
\begin{equation}\label{S:three}
 I_{111}=\frac\pi2(2k-1-2\eps)\int_0^1\!\!\dd x\,\dd y\,
 \frac{w^{k-1-\eps}}{\mathcal D(1-y)+\frac12P_{13}(1-x)y},
\end{equation}
with $\mathcal D=(1-x+P_{12}x/2)(1-x+P_{23}x/2)$ and $w=(1-x)(1-y)$. Iterating Eq.~\eqref{S:rec} at $n=4$ multiplies the integral in $4+2k-2\eps$ dimensions by $-(1+2\eps)(-y_4)^k/(2k-1-2\eps)$. The prefactors cancel, and the sum over $k\geq1$ is geometric, $\sum_k(-y_4w)^k=-y_4w/(1+y_4w)$. The geometric expansion can be made in the onefold representation~\eqref{S:onefold} in a convergent dimension, where it is absolutely convergent for $|y_4|<1$. It extends by analytic continuation to all kinematics with $1+y_4w\neq0$ on $0\leq w\leq1$, which includes the physical region, $y_4\geq0$. This gives the four-denominator representation
\begin{equation}\label{S:four}
 I_{1111}=\sum_{i=1}^4x_{4,i}
 \Bigl[I_{111}^{(\bar i)}
 +\frac\pi2(1+2\eps)\,y_4\,T_i\Bigr]
\end{equation}
at $d=4-2\eps$ (\LetterEq{eq:fourmain}{18}), with
\begin{equation}\label{S:T0}
 T_i=\int_0^1\!\!\dd x\,\dd y\,
 \frac{w^{-\eps}}
 {[\mathcal D(1-y)+\frac12P_{13}(1-x)y]\,(1+y_4w)}
\end{equation}
for the face without direction $i$, whose vectors are labeled 1, 2, 3. For a face with massive vector 1, set $M=P_{11}/4$. The corresponding three-denominator shifted expression is
\begin{equation}\label{S:threeMass}
 I_{111}^{(1)}(4+2k-2\eps)=\frac\pi2(2k-1-2\eps)M^{k-\eps}
 \times\int_0^1\!\dd a\,\dd b\,
 \frac{(1-a)^{2k-1-2\eps}(1-b)^{k-1-\eps}N^{\eps-k}}{E}.
\end{equation}
Here $N,E$ are defined below. The same geometric summation then gives the one-mass block
\begin{equation}\label{S:T1}
 T_i=\Bigl(\frac{P_{11}}4\Bigr)^{1-\eps}\!\!\int_0^1\!\!\dd a\,\dd b\,
 \frac{(1-a)^{1-2\eps}(1-b)^{-\eps}N^{\eps}}
 {E\,[N+\frac14y_4P_{11}(1-a)^2(1-b)]},
\end{equation}
with $N=a(1-b)+\frac12P_{12}ab(1-a)+\frac14P_{11}(1-a)^2$ and $E=\frac14P_{11}(1-a)(1-b+\frac12P_{23}b)+\frac12P_{13}a(1-b)$. The same blocks give $I_{1111}(6-2\eps)=\frac\pi2(1-2\eps)\sum_ix_{4,i}T_i$. More generally, at $d=6+2r-2\eps$ ($r\geq0$), the four-denominator sum uses the same $T_i$ integrand multiplied by $w^r$ and the overall normalization $\pi(2r+1-2\eps)/2$. Here $w=(1-x)(1-y)$ for a massless face, and $w=M(1-a)^2(1-b)/N$ for a one-mass face. Iterating the five-denominator recurrence gives a power series in $y_5w$ with coefficients $(-\eps)_m/(1/2-\eps)_m$ and the overall factor $\pi(1+\eps)y_5$:
\begin{equation}\label{S:resum5}
 \sum_{m=0}^\infty\frac{(-\eps)_m}{(1/2-\eps)_m}(-y_5w)^m
 =1-2\mathcal P y_5w\int_0^1\!\dd s\,\frac{(1-s^2)^{-\eps}}{1+y_5w(1-s^2)},
\end{equation}
where $\mathcal P=\Gamma(1/2-\eps)/[\sqrt\pi\,\Gamma(-\eps)]$. This follows by the beta integral for $m\geq1$ and is continued from $|y_5w|<1$. Consequently
\begin{equation}\label{S:five}
 I_{11111}=\sum_{i=1}^5x_{5,i}\Bigl[I_{1111}^{(\bar i)}
 +\pi(1+\eps)\,y_5\sum_{j}x_{4,j}^{(\bar i)}\bigl(T_j+\mathcal P\,V_j\bigr)\Bigr]
\end{equation}
at $d=4-2\eps$, with $\mathcal P=-\eps+O(\eps^2)$ and the Gram data and blocks $T_j$ of the four vectors without $i$. Face labels $\bar i$ on $T_j,V_j$ are implicit. The block $V_j$ is obtained from the integrand of $T_j$ by replacing $1/(1+y_4w)$ with $-2y_5w\int_0^1\dd s\,(1-s^2)^{-\eps}/[(1+y_4w)(1+y_5(1-s^2)w)]$. Two shifts of Eq.~\eqref{S:rec} give the leading five-denominator remainder $\frac43\eps y_5^2I_5(8)$. Since $I_5(8)=\frac32\pi\cJ_6(3;\mathcal Q)$ with the matrix~\eqref{S:Qframe} of the five vectors, this implies the check $\sum_i x_{5,i}\sum_{j\ne i}x_{4,j}^{(\bar i)}V_j^{(\bar i)}(0)=-2y_5\cJ_6(3;\mathcal Q)$.

This remainder is the first instance of a simple even--odd pattern at higher multiplicity. For odd $n\geq3$ the genuinely $n$-denominator remainder after the lower-point integrals enters first at $O(\eps)$~\cite{Haug:2025sre}, with leading term $c_n\eps\,y_n^{(n-1)/2}I_n(n+3)$, where $c_n=2^{(n-1)/2}((n-3)/2)!/(n-2)!!$. For even $n\geq4$ the finite term already contains $y_n^{(n-2)/2}I_n(n+2)$. Both shifted integrals have hyperbolic-volume representations, involving the reference vectors with and without the frame vector, respectively.

\heading{Evaluation and branch conventions}
For four denominators, \texttt{AngularGPL} gives explicit coefficients through $\eps^5$ without masses and $\eps^4$ with one mass. For five denominators, \texttt{AngularGPL[p,k]} gives the pole ($k=-1$) and the finite term ($k=0$) for a generic exact matrix $p$ with zero or one mass. At the two massless and two one-mass benchmarks, \texttt{FivePointSeries} gives numerical coefficients through $\eps^3$ using tabulated blocks.

For the leading massless block $V_j(0)$, use \texttt{MasslessV0GPL} with the three products of the remaining face in the order $\{P_{12},P_{13},P_{23}\}/2$, followed by $y_4$ and $y_5$. Its real branch uses $A=P_{12}/2$, $B=P_{23}/2$, $C=P_{13}/2$, $0<A,B,C<1$, $y_4,y_5>0$, and $\mathcal D_*= (A+B-2AB-C)^2-4AB(1-A)(1-B)$ with $\mathcal D_*-4ABC<0$. The implementation also excludes $y_4=y_5$, $\mathcal D_*+4ABCy_5=0$, repeated poles in its rational chart, and inexact input. These conditions apply to this representation. Other kinematic regions require consistent branch continuation.

For the matrix routines in \texttt{AngularIntegrals.nb}, enter the full products $P_{ab}=p_a\cdot p_b$. The routines convert to $v_{aa}=P_{aa}/4$ and $v_{ab}=P_{ab}/2$ for $a\ne b$ where needed. The notebook and \texttt{README.TXT} give examples and the available orders for each family.

\ifdefined\InAngularLetter
  \expandafter 
\fi

\fi

\end{document}